\documentclass{article}
\usepackage{tikz}
\usepackage{amsmath,amssymb,amsthm}
\usepackage{url}
\usepackage[hidelinks,bookmarks=false]{hyperref}
\hypersetup{
  pdfauthor={L.Csirmaz},
  pdftitle={From Ruzsa-Szemeredi graphs to non-semialgebraicity of the entropy region},
  bookmarksopen=false,
  pdfkeywords={entropy region; Ruzsa-Szemerédi graphs; semialgebraic sets; information inequalities}
}

\newtheorem{theorem}{Theorem}
\newtheorem{lemma}[theorem]{Lemma}
\newtheorem{claim}[theorem]{Claim}

\newtheorem{corollary}[theorem]{Corollary}
\theoremstyle{remark}

\theoremstyle{definition}
\newtheorem{definition}{Definition}

\newcommand\Z{\mathbb{Z}}
\newcommand\R{\mathbb{R}}
\newcommand{\cond}[3]{(#1,#2\,|\,#3)}
\let\eps\varepsilon
\def\<{\langle}
\def\>{\rangle}

\title{\bf From Ruzsa--Szemer\'edi graphs to\\
non-semialgebraicity of the entropy region}

\author{Laszlo Csirmaz $^{1,2,*}$}
\date{\footnotesize\raggedright\setlength\parindent{20pt}
$^{1}$ \space {Alfr\'ed R\'enyi Institute of Mathematics, Budapest, Hungary}
\\
$^{2}$ \space {Institute of Information Theory and Automation, Prague, Czech Republic}
\\
$^{*}$ \space {csirmaz@renyi.hu} \\
}

\begin{document}

\maketitle

\begin{abstract}
\noindent
In 2007 Fero Mat\'u\v s proved that the closure of the four-variable entropy
region is not polyhedral. Whether it is at least semialgebraic stayed open
until recently, when Yohsuke Takahashi gave a negative answer, with a proof
formally verified in Lean \cite{PR}. This note is a human-readable account
of the same result, following Mat\'u\v s' original scheme. An infinite
family of entropy inequalities of Dougherty, Freiling and Zeger \cite{DFZ}
keeps a suitable two-dimensional projection of the region above a curve of
order $x/\log(1/x)$. A family of quasi-uniform distributions, built from
Ruzsa--Szemer\'edi graphs, puts points of the projection below a curve of
order $x/\sqrt{\log(1/x)}$. No semialgebraic curve fits between the two.

\medskip\noindent
\textbf{Keywords: }
{entropy region; Ruzsa--Szemerédi graphs; semialgebraic sets; information
inequalities}

\smallskip\noindent
\textbf{MSC: }
{94A17}

\end{abstract}

\section{Introduction}\label{sec:intro}

After Mat\'u\v s showed that $\bar\Gamma^*_{\!4}$, the closure of the
four-variable entropy region, is not polyhedral \cite{infinf}, the question
whether it is at least semialgebraic circulated among researchers for many
years. It was finally answered in the negative by Yohsuke Takahashi
\cite{PR}, whose proof is formally verified in Lean.

Mat\'u\v s' original and relatively cryptic proof that $\bar\Gamma^*_{\!4}$
is not polyhedral has been streamlined and simplified \cite{ihp16}. The main
idea can be summarized as follows. On the one hand, an infinite family of
entropy inequalities, also proved by Mat\'u\v s in the same paper,
restricts a well-chosen two-dimensional projection of the entropy region to
have points only above the quadratic curve $y=x^2$ in a neighborhood of the
origin. On the other hand, the max-min, or ``ringing bells,'' binary
distributions (see Section \ref{subsec:matus}) provide projection points
that are \emph{below} the quadratic curve $y=6x^2$ in the same neighborhood.
Mat\'u\v s' theorem now follows immediately from the fact that these curves,
in that neighborhood, cannot be separated by a polygonal line.

The same idea can be used to show that $\bar\Gamma^*_{\!4}$ is not
semialgebraic. Project the region onto some two-dimensional plane; use entropy
inequalities to provide a ``forbidden part'' and use concrete distributions
whose projections provide ``example points.'' If these sets cannot be
separated by a semialgebraic curve, we are done. A similar approach is behind
the unsuccessful attempt of Mejia and Montoya \cite{MM15}. The conference
presentation \cite{ihp16} discussed this line of attack on the problem and
offered two candidates, starting from the two opposite ends. The first one
starts from the inequalities: it takes a family of known entropy inequalities
from Dougherty et al.~\cite{DFZ} and computes the forbidden region they
determine. This region is bounded by a curve of order $y=O(x/\log(1/x))$.
Unfortunately, no distributions were known whose projections would even get
close to this curve. The second candidate starts from the examples: it takes
a family of distributions and computes the set of their projections.
Interestingly, these points approach the origin along a curve of the same
order $y=O(x/\log(1/x))$. For this candidate, however, no entropy
inequalities were known to bound the projection.

In November 2026, Yohsuke Takahashi announced that the problem whether
$\bar\Gamma^*_{\!4}$ is semialgebraic or not has been settled \cite{PR}. The
provided proof was formally verified in Lean. With substantial help from
Anthropic's Claude, the formal Lean code has been analyzed, and the proof
method extracted. The method turned out to be a variant of the first
possibility outlined above. The proof re-creates the same family of entropy
inequalities from \cite{DFZ} as above, providing a ``forbidden set'' outside
of $\bar\Gamma^*_{\!4}$. Next, the proof creates a family of distributions
providing ``example points'' and then concludes by showing that these two
sets are inseparable by a semialgebraic surface. (The Lean proof does not
take a two-dimensional projection; this is why it works with semialgebraic
surfaces rather than curves.)

Investigating properties of the sample distributions in the Lean code
led to a significantly simpler distribution family, based on the
Ruzsa--Szemer\'edi graph family \cite{RS}, that allowed us to complete the
first approach directly. The new family gives example points below a curve
of order $x/\sqrt{\log(1/x)}$, and no semialgebraic curve fits between
$x/\log(1/x)$ and $x/\sqrt{\log(1/x)}$.

\medskip

The rest of the paper is organized as follows. Section \ref{sec:setting}
introduces the notions used later. Section \ref{subsec:matus} gives an
account of Mat\'u\v s' proof that $\bar\Gamma^*_{\!4}$ is not polyhedral;
the main points are recapped in Section \ref{subsec:recap}. The proof that
the closure of the entropy region is not semialgebraic is in Section
\ref{sec:not-semi}. The distributions that form the ``example points'' are
described in Section \ref{sec:RS}; they are based on the Ruzsa--Szemer\'edi
graph family. Finally, Section \ref{sec:conclusions} discusses what these
distributions can and cannot do, explains why pushing them down to the
curve $x/\log(1/x)$ would need a combinatorial breakthrough, and lists
some open questions.

\section{Setting and notation}\label{sec:setting}

Discrete random variables are denoted by lowercase letters $a$, $b$, etc.;
$ab$ stands for the joint distribution of $a$ and $b$, or the marginal if
more variables have a joint distribution. $H(a)$ is the usual Shannon
entropy of $a$:
$$
    H(a)=\sum_i \; -p_i\log p_i,
$$
where $i$ runs over all values $a$ can take with positive probability $p_i$.
All logarithms are base 2. Mutual information and conditional mutual
information are denoted as
\begin{align*}
     (a,b)& =H(a)+H(b)-H(ab),      \\
\cond abc&=H(ac)+H(bc)-H(c)-H(abc).
\end{align*}
The Ingleton expression of the jointly distributed variables $a$, $b$, $c$,
$d$, in this order, is
$$
   [abcd]=-(a,b)+\cond abc+\cond abd+(c,d).
$$
The entropy profile of the distribution $abcd$ is the vector formed from the
Shannon entropies of its $15$ marginals. The \emph{entropy region
$\Gamma^*_{\!4}$} is the collection of these entropy profiles. Its closure
$\bar\Gamma^*_{\!4}$ is a convex cone; its elements are called \emph{almost
entropic} points, as they are limits of entropy profiles. All interior points
of $\bar\Gamma^*_{\!4}$ are entropic. By abuse of terminology, unless stated
otherwise,
``entropy region'' means its closure.

\section{The entropy region is not polyhedral}\label{subsec:matus}

The proof that the entropy region is not semialgebraic is an adaptation of
Fero Mat\'u\v s' proof that this region is not polyhedral, see
\cite{infinf}. This section sketches an ``untangled version'' of his proof.

The first ingredient is an infinite sequence of entropy inequalities from
the same paper \cite{infinf}, which we quote without proof.
\begin{theorem}
For each $k\ge 0$ the following is a $4$-variable entropy inequality:
\begin{equation}\label{eq:matus}
  k[abcd] + \cond bca + \frac{k(k+1)}2\big(\cond abc + \cond acb\big) \ge 0.
\end{equation}
\end{theorem}
The proof is an ingenious simultaneous induction on two five-variable
entropy inequalities. Putting
\begin{align*}
   \mathcal I &= -[abcd], \\
   \mathcal B &= \cond bca, \\
   \mathcal C &= \cond abc + \cond acb,
\end{align*}
inequality (\ref{eq:matus}) rewrites to
\begin{equation}\label{eq:1}
   - k\mathcal I + \mathcal B + \frac{k(k+1)}2 \mathcal C \ge 0
\end{equation}
which holds for every integer $k\ge 0$. Setting
\begin{equation}\label{eq:3}
    x = \frac{\mathcal I}{\mathcal I+2\mathcal B}, \quad
    y = \frac{\mathcal C}{\mathcal I+2\mathcal B},
\end{equation}
and assuming $\mathcal I>0$, we have $0< x\le 1$,
and (\ref{eq:1}) gives, for all $k\ge 1$,
$$
   y-x^2 \ge \biggl( \frac1k -x \biggr) \biggl(x- \frac1{k+1}\biggr).
$$
Choosing $k$ so that $x$ is between $1/k$ and $1/(k+1)$, the right-hand side
is non-negative. Thus $y\ge x^2$ holds for every $abcd$ distribution with
$\mathcal I\ge 0$ and $\mathcal I+2\mathcal B\neq 0$, in particular, when the
Ingleton inequality is violated.

\smallskip

\begin{figure}[htb]\centering
\begin{tikzpicture}
\begin{scope}
\clip (-0.8,-0.8) rectangle (10,6);
\draw(0,0) node[above right=-3.5pt]{\scalebox{0.25}{\includegraphics{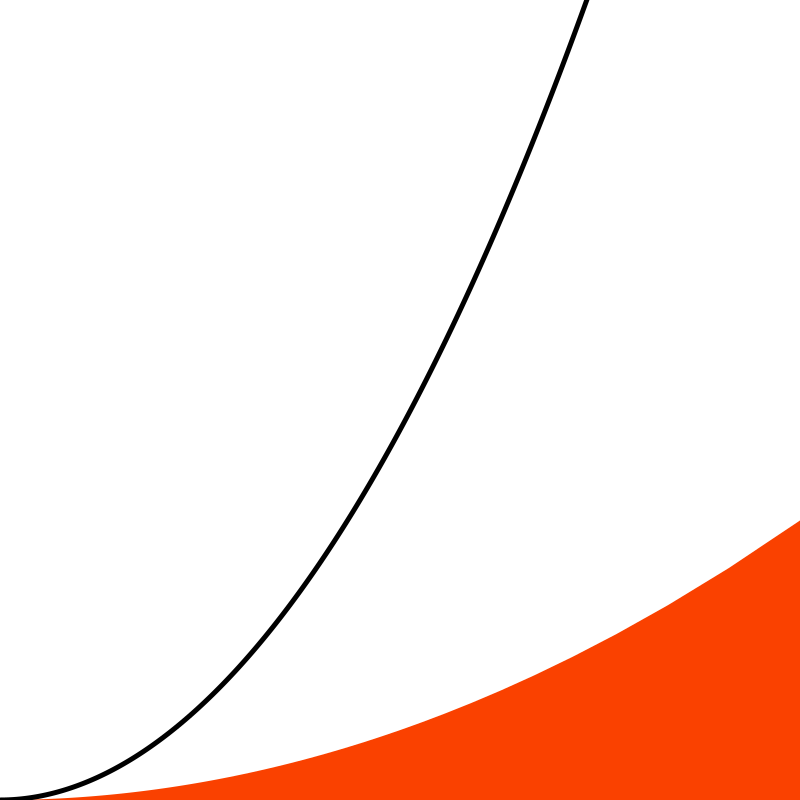}}};
\end{scope}
\draw[->] (0,0)--(0,6.2);
\draw[->] (0,0)--(8,0);
\draw (8,-0.1) node[right]{$x$};
\draw(-0.05,6) node[left]{$y$};
\draw[thin] (3.53,0)--(3.53,6);
\draw[thin] (0,4.95)--(7.5,4.95) (0,2.47)--(7.5,2.47);
\draw (0,4.95) node[left]{\small 0.02} (0,2.47) node[left]{\small0.01};
\draw (0,0) node [below]{\small0} (3.53,0) node[below]{\small 0.05} 
   (7.07,0) node[below]{\small0.1};
\draw (8.5,1.8) node[text width=2cm,text centered]{forbidden\\by\\Mat\'u\v s};
\draw[->,thick] (8.1,1.8) --(5.5,0.8);
\draw[->,thick] (6.5,4.2) node[above]{ringing bells}--(3.78,3.5);
\end{tikzpicture}
\vskip -15pt
\caption{The entropy region is not polyhedral.}\label{fig:1}
\end{figure}

The closure of the entropy region is a closed convex cone, and so is its
$\mathcal I\ge 0$ part; the intersection with the $\mathcal I+2\mathcal B=1$
hyperplane is also convex and closed. The two-dimensional set of pairs
$(x,y)$ defined in (\ref{eq:3}) as $\mathbf q$ runs over the almost entropic
points with $\mathcal I\ge 0$ and $\mathcal I+2\mathcal B>0$ is the image of
this intersection under the linear map $\mathbf q\mapsto(\mathcal I,
\mathcal C)$; consequently it is also convex. The family of inequalities in
(\ref{eq:matus}) restricts this convex projection to $y\ge x^2$; therefore
it avoids the red part depicted in Figure \ref{fig:1}.

On the other hand, we have a sequence of distributions for which the
corresponding $(x_i,y_i)$ values converge to $(0,0)$ along a quadratic
curve:
$$
   x_i\to 0 \quad \text{ and } \quad
   y_i = \frac{4}{\ln 2} x_i^2+o(x_i^2).
$$ 
Such examples are provided by the max-min, also called ``ringing bells,''
distributions: here $a,b,c,d$ are binary and $a=\max\{c,d\}$ and $b=\min\{c,d\}$.
Let $s=2+2\eps$, where $\eps\to 0$, and set the probabilities as
$$\def\mstr{\rule{0pt}{12pt}}
\begin{array}{|c|c|c|c|c|}
\multicolumn{1}{c}{a}&
\multicolumn{1}{c}{b}&
\multicolumn{1}{c}{c}&
\multicolumn{1}{c}{d}&
\multicolumn{1}{c}{\text{Prob}} \\
\hline
\mstr 0 & 0 & 0 & 0 & \eps/s \\
\mstr 1 & 0 & 0 & 1 & 1/s \\
\mstr 1 & 0 & 1 & 0 & \eps/s \\
\mstr 1 & 1 & 1 & 1 & 1/s \\
\hline
\end{array}
\qquad \qquad
\begin{array}{r@{\;=\;}l}
 \mathcal I & \eps/2+O(\eps^2), \\[3pt]
 \cond abc  & 0, \\[3pt]
 \cond bca  & 1+O(\eps\log\eps), \\[3pt]
 \cond acb & \displaystyle \frac1{2\ln 2}\eps^2+O(\eps^3).
\end{array}
$$
With this distribution,
$$
   x = \eps/4+O(\eps^2\log(1/\eps)), \qquad
   y=\eps^2/(4\ln 2) + O(\eps^3\log(1/\eps)),
$$
providing the required sequence.

The proof of the claim that the entropy region is not polyhedral can be
completed as follows. If the entropy region were polyhedral, then the
projection onto the $xy$-plane would also be polyhedral. Near the origin,
the ``forbidden part'' $y<x^2$ and the example sequence $y_i\approx (4/\ln
2)x_i^2$ are separated by the polyhedral boundary. However, no straight line
segment starting from the origin, no matter how short it is, separates them.
This contradiction concludes the proof.

\subsection{Recap the main steps}\label{subsec:recap}

In summary, the main steps for proving that the entropy region is not
polyhedral were the following.
\begin{enumerate}
\item Cut the closure of the entropy region $\bar\Gamma^*_{\!4}$ by the
closed half-space $[abcd]\le 0$, and denote this intersection by $\Upsilon$.
If $\bar\Gamma^*_{\!4}$ is polyhedral, then so is $\Upsilon$. This
intersection is also a closed convex cone.

\item Pick a boundary point $\mathbf p\in\Upsilon$ and a hyperplane
$\mathcal H$ through $\mathbf p$. The intersection $\mathcal H\cap \Upsilon$
is also convex, closed, and it is polyhedral when $\Upsilon$ is.

We remark that $\Upsilon$ is a cone; thus translating $\mathcal H$
moves $\mathbf p$ along the boundary ray, and the intersection $\mathcal
H\cap\Upsilon$ is only dilated.

\item Pick two vectors, $\mathbf x$ and $\mathbf y$, and project $\mathcal H
\cap \Upsilon$ onto the two-dimensional subspace spanned by $\mathbf x$ and
$\mathbf y$. In other words, consider the two-dimensional set
$$
 \Psi =   \big\{ (x,y)\in\R^2:\; 
      x=\mathbf x\cdot \mathbf q, ~ y=\mathbf y\cdot\mathbf q, ~
      \mathbf q \in \mathcal H\cap \Upsilon\big\}.
$$
Observe that $\Psi$ is a convex subset of the two-dimensional plane,
and it is polyhedral when $\bar\Gamma^*_{\!4}$ is.

\item Using linear entropy inequalities, determine a ``forbidden set''
$\Psi^-$ that contains no interior points of $\Psi$.

\item Using concrete distributions, find a set of ``witnesses,'' namely a
set of points $\Psi^+\subseteq \Psi$.

\item Prove that no polygonal curve $\ell$ separates $\Psi^-$ and $\Psi^+$,
where ``separating'' means that $\Psi^-$ is on the non-positive side of
$\ell$, and $\Psi^+$ is on the non-negative side of $\ell$.

\end{enumerate}

\section{The entropy region is not semialgebraic}\label{sec:not-semi}

The proof follows the above reasoning step by step, replacing ``polyhedral''
by ``semialgebraic.'' The choice of the normalization hyperplane $\mathcal
H$ in step 2, and of the vectors for the two-dimensional projection can be
adjusted to a known promising family of entropy inequalities---this determines
the forbidden set $\Psi^-$, and then we need a matching witness set $\Psi^+$;
or can be adjusted to a set of promising distributions---when $\Psi^+$ is
known and we need matching entropy inequalities. Candidates have been worked
out for both scenarios \cite{ihp16}; the existence of the matching parts
was left open. The recent breakthrough \cite{PR} fills the gap
in the first approach: it provides a sequence of distributions that enables
us to conclude that the entropy region is not semialgebraic.

\subsection{The forbidden part $\Psi^-$}\label{subsec:forbidden}

The inequality family that provides the forbidden set is the exponential
family found by Dougherty, Freiling and Zeger \cite[Theorem 10]{DFZ}. This
DFZ family consists of inequalities from a much larger family called ``book
inequalities'' \cite{book-ineq}. We quote the DFZ family without proof; note that in
\cite{DFZ} it is indexed by $s=k+1$.
\begin{theorem}[Dougherty, Freiling and Zeger \cite{DFZ}]\label{thm:DFZ}
For every integer $k\ge 1$ the following inequality holds for every
distribution on $abcd$:
\begin{align*}
  (2^k-1)[abcd] &+\cond abc + k2^{k-1}\bigl(\cond acb+\cond bca\bigr) +{}\\
                &+(k2^{k-1}-2^k+1)\bigl(\cond adb+\cond bda\bigr)\ge0.
\end{align*}
\end{theorem}
Following the pattern of Section \ref{subsec:matus}, put
\begin{align*}
  \mathcal I &= -[abcd], \\
  \mathcal B &= \cond abc, \\
  \mathcal C &= \cond acb+\cond bca+\cond adb+\cond bda.
\end{align*}
Note that $\mathcal B$ and $\mathcal C$ are not the same quantities as in
Section~\ref{subsec:matus}; only $\mathcal I$ is unchanged.
The normalizing hyperplane will be $\mathcal I+\mathcal B = 1$, and set
\begin{equation}\label{eq:n3}
  x = \frac{\mathcal I}{\mathcal I+\mathcal B}, \quad
  y = \frac{\mathcal C}{\mathcal I+\mathcal B},
\end{equation}
see the analog formulas in (\ref{eq:3}).

\begin{lemma}\label{lem:forbidden}
Every almost entropic point with $\mathcal I+\mathcal B>0$ satisfies
$$
y\;\ge\;\frac{2^kx-1}{k\,2^{k-1}}\qquad\text{for every integer }k\ge1.
$$
Consequently, $y>x/(2+\log(1/x))$ for $0<x\le1$, and
$$
  y > \frac{x}{\log(1/x)} \quad \text{ for } \quad 0<x<1/16.
$$
\end{lemma}

\begin{proof}
For $k\ge1$ we have $0\le k2^{k-1}-2^k+1\le k2^{k-1}$, and $\mathcal C\ge
0$, so Theorem \ref{thm:DFZ} gives
$$
    -(2^k-1)\mathcal I + \mathcal B + k2^{k-1}\mathcal C \ge 0.
$$
Divide by $\mathcal I+\mathcal B$ and use
$\mathcal B/(\mathcal I+\mathcal B)=1-x$ to get $k2^{k-1}y\ge 2^kx-1$.

Write the lower bound for $y$ as $(2x/k)\bigl(1-1/(2^kx)\bigr)$. Take the
least $k$ with $2^kx\ge2$: then $k\ge1$, $2^{k-1}x<2$, so $k<2+\log(1/x)$,
and the bound is at least $x/k$. For the second claim, let $L=\log(1/x)>4$,
and let $k=2+L+t$ be the smallest integer with $k\ge2+L$, so $0\le t<1$.
Then $2^kx=2^{2+t}$, and the bound exceeds $x/L$ if and only if
$L(1-2^{-1-t})>2+t$. As $L>4$, this follows from $4(1-2^{-1-t})\ge2+t$,
that is, from $2^{1-t}\le2-t$, which is $2^u\le1+u$ for $u=1-t\in(0,1]$.
\end{proof}
%

The stronger asymptotic estimate
$$
    y\;\ge\; (2-o(1))\,\frac{x}{\log(1/x)} \qquad (x\to 0)
$$
can be proved by a similar reasoning. Each single bound
in Lemma~\ref{lem:forbidden} is at most
$2x/\log(1/x)$: it is nonpositive when $2^kx\le1$, and smaller than
$2x/k<2x/\log(1/x)$ when $k>\log(1/x)$. So the DFZ family provides the
excluded region $\Psi^- = \{y<f(x)\}$ with $f(x)\sim 2x/\log(1/x)$ as $x\to
0$.

\subsection{The witness part $\Psi^+$}\label{subsec:example}

The excluded region $\Psi^-$ is bounded by the curve $y=
x/\log(1/x)$; to complete the proof, we need a sequence of distributions
that provides a set of points that cannot be separated from $\Psi^-$ by a
semialgebraic curve. The existence of such distributions was an open problem,
and has been solved recently in the affirmative \cite{PR}. The existence is
stated as Theorem \ref{thm:main}; the construction is postponed to
Section \ref{sec:RS}.

\begin{theorem}\label{thm:main}
As $m\to\infty$ through the odd integers, there are distributions that satisfy
$\mathcal I_m>0$ for all large enough $m$, and moreover
$$
  x_m=\frac{1}{m^{1+o(1)}} \quad \text{ and }
   \quad  y_m \le (8\sqrt2+o(1))\,\frac{x_m}{\sqrt{\log(1/x_m)}}.
$$
\end{theorem}

The value of the constant $8\sqrt2$ plays no role in what follows; in
fact, only $y_m/x_m\to0$ will be used. The points $(x_m,y_m)$ tend to
the origin, which is itself in $\Psi$: it comes from the distribution
where $a=b=d$ is a uniform bit and $c$ is constant, which has
$\mathcal I=\mathcal C=0$ and $\mathcal B=1$. The distribution where
$a=c$ is a uniform bit and $b$, $d$ are constant has
$\mathcal I=\mathcal B=0$ and $\mathcal C=1$; adding non-negative
multiples of its entropy vector shows that $\Psi$ is closed upwards.
Consequently all points on the non-negative $y$ axis are in $\Psi$,
and by convexity, so are all points on and above the line segments
between $(x_{m+2},y_{m+2})$ and $(x_m,y_m)$.

Suppose now that $\bar\Gamma^*_{\!4}$ is semialgebraic. Then so is
$\Psi$, a linear image of a semialgebraic set, and so is its lower
boundary $g(x)=\inf\{y:(x,y)\in\Psi\}$, by the Tarski--Seidenberg
principle \cite{BCR}. The function $g$ is convex and non-negative,
$g(0)=0$, and it is finite on some interval $[0,\eps)$, thus it is
continuous there. A continuous semialgebraic function of one variable
has a Puiseux expansion \cite{BCR}: either
$g\equiv0$ near $0$, or $g(x)=\gamma\,x^q(1+o(1))$ as $x\to0^+$ with
$\gamma\ne0$ and $q$ rational. Lemma~\ref{lem:forbidden} gives
$g(x)/x>1/\log(1/x)$, so $g\not\equiv0$, $\gamma>0$ and $q\le1$.
Then $g(x)/x$ tends to $\gamma$ or to $+\infty$ as $x\to0$, while
Theorem~\ref{thm:main} gives $g(x_m)/x_m\le y_m/x_m\to0$. This
contradiction shows that $\bar\Gamma^*_{\!4}$ is not semialgebraic.

\section{The Ruzsa-Szemer\'edi distributions}\label{sec:RS}

A bipartite graph $G$ with parts $I$ and $J$ is a \emph{Ruzsa--Szemerédi
graph}, an RS graph for short, if both parts have the same number of vertices
$|I|=|J|=m$, and its edge set is the disjoint union of the same number of
matchings $M_1,\dots,M_m$ each of which is induced: no edge of $G$ joins
endpoints of two different edges of the same $M_k$, see \cite{RS}. RS graphs
sit right at the crossroads of combinatorics, number theory, and theoretical
computer science, helping researchers understand the tension between local
sparsity and global density. We consider only the case when $G$ is
$r$-regular: every vertex has degree $r$ and $|M_k|=r$ for every matching
$M_k$.

Using Szemer\'edi's regularity lemma, Ruzsa and Szemer\'edi proved in
\cite{RS} that an RS graph can have at most $o(m^2)$ edges, thus $r=o(m)$.
From the other side, they gave constructions where $r$ exceeds any power
$m^\alpha$ with $\alpha<1$. 

\begin{theorem}[Ruzsa--Szemer\'edi \cite{RS}]\label{thm:RS}
For each odd $m\ge 3$ there exists an $RS$ graph $G$ with
$$
   r \ge \frac{m}{2^{O(\sqrt{\log m})}}.
$$
\end{theorem}
\begin{proof}
The standard method to define an RS graph is to use an odd order Abelian
group $E$ with $|E|=m$ and a set $S\subseteq E$, $|S|=r$, that contains no
$3$-term arithmetic progression (AP), see \cite{FGR}. Parts $I$ and $J$ are
copies of $E$. For each $e\in E$ the matching $M_e$ has $r$ edges
$(e-s,e+s)$. It is easy to check that this graph is indeed RS.

Large subsets of integers between $1$ and $N$ without $3$-term AP were
constructed by F.~A.~Behrend \cite{Be}; he used the fact that the lattice
points on the surface of a $d$-dimensional sphere do not contain three
points on a line. For odd $m\ge 3$, his construction yields a $3$-term
AP-free subset $S$ of the cyclic group $\mathbb Z_m$ of size
$$
    |S| \ge m\cdot 2^{-c_0\sqrt{\log m}}
$$
for $c_0=2\sqrt 2+o(1)$. This proves the claim.
\end{proof}

Fix the regular RS graph $G$. Denote its parts by $|I|=|J|=m$, the induced
matchings by $M_1$, \dots, $M_m$, and set $r=|M_\ell|$. Thus each vertex of
$G$ has degree $r$, and $G$ has $m\cdot r$ edges.
For an integer $k\in [1,m]$ the indicator $\mathbf1_k\in\{0,1\}^m$ has $1$
at index $k$, and $0$ elsewhere.

\begin{definition}
The distribution on $abcd$ associated with $G$ is defined as follows. Draw
a uniform edge $(i,j)$ of $G$, and draw a uniform zero-one vector
$w\in\{0,1\}^m$ independently. Let $k$ be the index of the unique matching
$M_k$ that contains the edge $(i,j)$. Set the values of $abcd$ by
\begin{align*}
   a &= w, \\
   b &= w\oplus\mathbf1_k, \\
   c &= ( i,\<w_\ell: i\notin M_\ell\>), \\
   d &= (j, \<w_\ell: j\notin M_\ell\>).
\end{align*}
\end{definition}

Observe that neither $c$ nor $d$ knows the value of $w_k$, while $c$ and $d$
together know the edge $(i,j)$ and all $w_\ell$ except for $w_k$.

\begin{claim}\label{claim:table}
The support and fibre sizes for subsets of $abcd$ are
\begin{center}
\begin{tabular}{|l|l|l|}
\hline
\rule{0pt}{10pt}subset & support size & fibre size \\ \hline
\rule{0pt}{12pt}%
$a$, $b$  & $2^m$         & $m\, r$ \\
$c$, $d$  & $m\,2^{m-r}$   &$r\,2^r$   \\
$ab$, $ac$, $ad$, $bc$, $bd$
          & $m\,2^m$       & $r$ \\
$cd$      & $m\, r\,2^{m-1}$  & $2$ \\
$abc$, $abd$, $acd$, $bcd$, $abcd$
          & $m\, r\,2^m$  & $1$ \\
\hline
\end{tabular}
\end{center}
\end{claim}
\begin{proof}
All $m\cdot r\cdot 2^m$ outcomes are equally likely.
Furthermore, $a$ and $b$ together give $a\oplus b=\mathbf1_k$, thus $k$,
therefore $ab \leftrightarrow \<w,M_k\>$.
Also, $ac \leftrightarrow \<w,i\>$, and $bc\leftrightarrow
\<w\oplus\mathbf1_k,i\>$.
Because $i,j$ determine $M_k$, $cd$ determines all bits of $w$ except
the one at position $k$.
\end{proof}

\begin{corollary}\label{cor:info}
Put $\delta=\log(m/r)$. Information quantities of $(a,b,c,d)$ are:
$$
\begin{aligned}
(a,b)&=m-\log m,\\
\cond abc=\cond abd&=r-\log r,\\
\cond acb=\cond bca&=\cond adb=\cond bda=\delta,\\
(c,d)&=\delta+m-2r+1.
\end{aligned}
$$
Hence
$$
\mathcal I=\log m-3\delta-1,\qquad \mathcal C=4\delta,\qquad
\mathcal I+\mathcal B=r-2\delta-1,
$$
$$
x=\frac{\log m-3\delta-1}{r-2\delta-1},\qquad
y=\frac{4\delta}{r-2\delta-1},
$$
$$
\frac yx=\frac{\mathcal C}{\mathcal I}=\frac{4\delta}{\log m-3\delta-1}.
$$
The distribution satisfies $\mathcal I> 0$ if and only if
$r^3>2m^2$.
\end{corollary}

\begin{proof}
Direct computation from Claim~\ref{claim:table}.
For example,
$\cond acb=H(ab)+H(bc)-H(b)-H(abc)=\log m-\log r$, and
$\mathcal I=(a,b)-2\mathcal B-(c,d)=2\log r-\log m-\delta-1
=\log m-3\delta-1$. The last expression equals $3\log r-2\log m-1$,
which is positive if and only if $r^3>2m^2$.

Intuitively, $a$ is a random word and $b$ is its copy with a single
bit flipped at a random position $k$, which explains $(a,b)=m-\log m$.
Given $c$, the pair $(a,b)$ is of the same kind on the $r$ bits of the
matchings that contain $i$, which explains $\cond abc=r-\log r$.
\end{proof}

We have all ingredients to complete the proof of Theorem \ref{thm:main},
and thus the proof that the closure of the entropy region is not
semialgebraic.

\begin{theorem}\label{thm:main2}
As $m\to\infty$ through the odd integers, these RS distributions satisfy
$\mathcal I>0$ for all large $m$, $\log(1/x)=(1+o(1))\log m$, and
$$
\frac yx=\frac{\mathcal C}{\mathcal I}\;\le\;\frac{4c_0}{\sqrt{\log(1/x)}}.
\qquad 4c_0\approx11.3+o(1).
$$
\end{theorem}

\begin{proof}
We have $\delta=\log(m/r)\le c_0\sqrt{\log m}$ by Theorem \ref{thm:RS}. Thus
$\mathcal I=\log m-3\delta-1=(1-o(1))\log m$, which is positive for large
$m$. Therefore
$$
\frac{\mathcal C}{\mathcal I}=\frac{4\delta}{\mathcal I}\le
 \frac{4c_0}{\sqrt{\log m}}.
$$
For the abscissa $x$, $\log(\mathcal I+\mathcal B)=\log r+o(1)$ and
$\log \mathcal I=\log\log m+o(1)$. As $\log r=\log m-\delta$, this gives
$\log(1/x)=\log(\mathcal I+\mathcal B)-\log\mathcal I
=\log r-\log\log m+o(1)=(1+o(1))\log m$, and the claim follows.
\end{proof}

\section{Conclusions}\label{sec:conclusions}

The closure of the four-variable entropy region is not semialgebraic. In
the projection of Section \ref{sec:not-semi}, the DFZ inequalities keep
$\bar\Gamma^*_{\!4}$ above a curve of order $x/\log(1/x)$, the
Ruzsa--Szemer\'edi distributions put points below a curve of order
$x/\sqrt{\log(1/x)}$, and no semialgebraic curve fits between the two. We
close with some remarks on these distributions, and with questions they
leave open.

\paragraph{Limits of the construction.} Can the distributions of Section
\ref{sec:RS} get down to the curve $x/\log(1/x)$, showing that the DFZ
bound is essentially sharp? They cannot. By Corollary \ref{cor:info},
$\mathcal I>0$ forces $3\delta<\log m$; then $y/x\ge4\delta/\log m$ and
$\log(1/x)\ge(2/3-o(1))\log m$, thus
$$
   \frac{y\log(1/x)}{x}\;\ge\;\Bigl(\frac83-o(1)\Bigr)\,\delta.
$$
Reaching the rate $x/\log(1/x)$ would need $\delta=O(1)$, that is,
$r\ge\eps m$ for some fixed $\eps>0$, which is excluded by the
Ruzsa--Szemer\'edi theorem $r=o(m)$. For the graphs of Theorem
\ref{thm:RS} this is the theorem of Brown and Buhler \cite{BB}: a
progression-free subset of an abelian group $E$ of odd order has
$o(|E|)$ elements; Frankl, Graham and R\"odl \cite{FGR} derived it from
the Ruzsa--Szemer\'edi theorem by essentially the same construction. Even
an exponent better than $1/2$ in Theorem \ref{thm:main2} is out of reach
for now: points below $x/(\log(1/x))^\alpha$ with some $\alpha>1/2$
would need $m/r=2^{O((\log m)^{1-\alpha})}$, while no RS graphs with
$m/r=2^{o(\sqrt{\log m})}$ are known. In cyclic groups even more is true.
A progression-free subset of $\Z_m$ is also progression-free in
$\{0,\dots,m-1\}$, thus by the Kelley--Meka theorem \cite{KM}, with the
exponent improved to $1/9$ by Bloom and Sisask \cite{BS}, it has at most
$m\,2^{-\gamma(\log m)^{1/9}}$ elements for some $\gamma>0$.
Consequently $\delta\ge\gamma(\log m)^{1/9}$ and $\mathcal C/\mathcal
I\ge4\gamma\,(\log m)^{-8/9}$; in cyclic groups these distributions stay
above a curve of order $x/(\log(1/x))^{8/9}$. A recent preprint by
Raghavan \cite{Ra} claims the bound $m\,2^{-c(\log m)^{1/6}/\log\log m}$;
if it holds, $8/9$ can be replaced by $5/6$, up to a $\log\log(1/x)$
factor.

\paragraph{General Ruzsa--Szemer\'edi distributions.} Nothing in Section
\ref{sec:RS} needs the graph to be square or to come from a group. Let
both parts of $G$ have $n$ vertices, let its edges be partitioned into
$m$ induced matchings of size $\mu$, and let every vertex be covered by
exactly $r$ of them; thus $nr=m\mu$, and the square case is $n=m$,
$\mu=r$. The same definition of $abcd$ gives
$$
\begin{array}{r@{\;=\;}l}
  (a,b) & m-\log m,\\[3pt]
  \cond abc=\cond abd & r-\log r,\\[3pt]
  \cond acb=\cond bca=\cond adb=\cond bda & \log(n/\mu),\\[3pt]
  (c,d) & \log(n/r)+m-2r+1,
\end{array}
$$
thus $\mathcal I=3\log r-\log m-\log n-1$ and $\mathcal C=4\log(n/\mu)$.
As $r\le\min\{m,n\}$, we have $\mathcal I<\log r$, while
$\log(1/x)\ge(1-o(1))\log r$. Hence the rate $x/\log(1/x)$ needs
$\mathcal C=O(1)$, that is, induced matchings of linear size, together
with $\mathcal I\ge\eps\log r$ for some fixed $\eps>0$. The latter gives
$(2-\eps)\log m>\log n$, so there must be at least $n^{1/2+\eps/4}$
matchings. No known bound excludes such graphs, but the best known
constructions with induced matchings of linear size have only
$n^{c/\log\log n}$ of them \cite{FLNRRS}, see also \cite{CF,FHS}. Thus pushing
Ruzsa--Szemer\'edi distributions down to the curve $x/\log(1/x)$ is
impossible with square graphs, and with general ones it would need a
combinatorial breakthrough.

\paragraph{Where the points lie.} For $T\subseteq\{a,b,c,d\}$ let
$\mathbf u_T$ denote the entropy profile of the distribution in which the
variables in $T$ are copies of the same uniform bit, and the others are
constant. The Ingleton score $\mathcal I/H(abcd)$ of the distributions in
Theorem \ref{thm:main2} is $(1+o(1))(\log m)/m$, which tends to zero: the
points approach the Ingleton hyperplane from the violating side.
Normalized by $H(abcd)$, all fifteen entropies tend to $1$, that is, the
points converge to the ray of $\mathbf u_{abcd}$. The violation starts at
a concrete, if astronomical, size. Let $N=(m+1)/2$, and choose $h$ with
$(2h-1)^{12}\le N<(2h+1)^{12}$. The vectors of $\{0,\dots,h-1\}^{12}$ on
the most populous sphere, read as numbers in base $2h-1$, form a
progression-free subset of $\{0,\dots,N-1\}$, which remains
progression-free in $\Z_m$, with at least $h^{12}/(12(h-1)^2+1)$
elements. For $h\ge80$ this exceeds $2N^{2/3}$, thus $r^3>8N^2>2m^2$, and
the distribution violates the Ingleton inequality for every odd
$m\ge2\cdot159^{12}-1\approx2^{88.8}$.

\paragraph{Other boundary points.} Both proofs are local. The ringing
bells distributions converge to $\mathbf u_{bc}$, and the normalized
Ruzsa--Szemer\'edi distributions to $\mathbf u_{abcd}$; both points lie
on the Ingleton hyperplane. The argument of Section \ref{subsec:matus}
shows that $\bar\Gamma^*_{\!4}$ is not polyhedral in any neighborhood of
$\mathbf u_{bc}$. Similarly, $\bar\Gamma^*_{\!4}$ is not semialgebraic in
any neighborhood of $\mathbf u_{abcd}$: replace $\Psi$ by the projection
of the part of $\bar\Gamma^*_{\!4}$ in a small cone around $\mathbf
u_{abcd}$; this projection still contains $(x_m,y_m)$ for all large $m$,
and the Puiseux argument works for its lower boundary on some interval
$(0,\eps)$. What about other boundary points? Near a boundary point that
satisfies all six Ingleton inequalities strictly, $\bar\Gamma^*_{\!4}$
coincides with the polyhedral cone cut out by the Shannon and Ingleton
inequalities: this cone is the closure of the cone of linear rank
functions \cite{HRSV}, thus all its points are almost entropic. So the
interesting points lie on an Ingleton hyperplane or beyond it. At which
of them is $\bar\Gamma^*_{\!4}$ locally polyhedral, or locally
semialgebraic? Is it semialgebraic near $\mathbf u_{bc}$? Are the
exceptional points rare, perhaps confined to the single-bit profiles
$\mathbf u_T$, or do they fill a substantial part of the boundary?

\paragraph{Closing the gaps.} In Mat\'u\v s' projection the gap is only a
constant factor: the lower boundary $g$ of the projection satisfies
$x^2\le g(x)\le(4/\ln2+o(1))\,x^2$. Does $g(x)/x^2$ converge, and to
what? In the projection of Section \ref{sec:not-semi} the gap is much
wider: $g(x)\ge(2-o(1))\,x/\log(1/x)$, while
$g(x_m)=O(x_m/\sqrt{\log(1/x_m)})$. Is $g(x)$ of order
$x/(\log(1/x))^\alpha$ for some $\alpha\in[1/2,1]$, and if so, for which
$\alpha$? Lowering the upper bound needs new distributions; by the
remarks above, Ruzsa--Szemer\'edi distributions can do it only with new
combinatorics. Raising the lower bound needs entropy inequalities beyond
the DFZ family, and here the Ruzsa--Szemer\'edi distributions become a
tool. Since $y\log(1/x)/x=(4+o(1))\delta$ when $\delta=o(\log m)$,
entropy inequalities that force $y\ge\psi(x)\,x/\log(1/x)$ with
$\psi(x)\to\infty$ would give $m/r\to\infty$ for every sequence of
regular square RS graphs: an information-theoretic proof of the
Ruzsa--Szemer\'edi theorem, at a rate depending on $\psi$.

\paragraph{Other uses of the Ruzsa--Szemer\'edi distributions.} One use
has just been described: through Corollary \ref{cor:info}, information
inequalities and bounds on RS graphs constrain each other. The
construction is flexible: it accepts any regular RS graph, and its general
form has the parameters $n$, $m$, $\mu$, $r$. This may help to explore
the boundary near $\mathbf u_{abcd}$ in other directions and in other
projections. As Ingleton violators, however, these distributions are
weak: their Ingleton score tends to zero. Hypergraph analogues of RS
graphs, for example those built from sets without longer arithmetic
progressions, might give similar distributions on more than four
variables. Finally, RS graphs have found many applications in theoretical
computer science; it would be interesting to see whether the associated
distributions are useful in information-theoretic settings where Ingleton
violation matters, such as network coding or secret sharing.

{\raggedright

}


\begin{thebibliography}{99}
\bibitem{Be} F. A. Behrend, On sets of integers which contain no three
  terms in arithmetical progression, \emph{Proc. Nat. Acad. Sci.} USA 32
  (1946), 331--332.
\bibitem{BS} T. F. Bloom and O. Sisask, An improvement to the
  Kelley--Meka bounds on three-term arithmetic progressions,
  arXiv:2309.02353 (2023).
\bibitem{BCR} J. Bochnak, M. Coste and M.-F. Roy, \emph{Real Algebraic
  Geometry}, Ergebnisse der Mathematik und ihrer Grenzgebiete (3) 36,
  Springer, Berlin, 1998.
\bibitem{BB} T. C. Brown and J. P. Buhler, A density version of a
  geometric Ramsey theorem, J. Combin. Theory Ser. A 32 (1982), 20--34.
\bibitem{CF} D. Conlon and J. Fox, Graph removal lemmas, in:
  \emph{Surveys in Combinatorics 2013}, London Math. Soc. Lecture Note
  Ser. 409, Cambridge Univ. Press, 2013; arXiv:1211.3487.
\bibitem{book-ineq}  L.~Csirmaz,
\emph{Book inequalities},
IEEE Transactions on Information Theory, 2014, {\bf 60}(11) 6811--6818.
%
\bibitem{ihp16} L.~Csirmaz,
\emph{Geometry of the Entropy Region (Part~3 of~3)},
talk/video and slides (part~3), 
2016 Nexus of Information and Computation Theories (Institut Henri Poincar\'e / CARM\'IN), 2016.
Available at: 
\url{https://www.carmin.tv/en/video/geometry-of-the-entropy-region-3-3} (video) and
\url{https://www.renyi.hu/~csirmaz/geom3.pdf} (slides).

%

\bibitem{DFZ} R. Dougherty, C. Freiling and K. Zeger, Non-Shannon
  information inequalities in four random variables, arXiv:1104.3602.
\bibitem{FLNRRS} E. Fischer, E. Lehman, I. Newman, S. Raskhodnikova,
  R. Rubinfeld and A. Samorodnitsky, Monotonicity testing over general
  poset domains, in: \emph{Proc. 34th Annual ACM Symposium on Theory of
  Computing (STOC 2002)}, ACM, 2002, 474--483.
\bibitem{FHS} J. Fox, H. Huang and B. Sudakov, On graphs decomposable
  into induced matchings of linear sizes, \emph{Bull. London Math. Soc.}
  49 (2017); arXiv:1512.07852.
\bibitem{FGR} P. Frankl, R. L. Graham and V. R\"odl, On subsets of
  abelian groups with no 3-term arithmetic progression, J. Combin.
  Theory Ser. A 45 (1987), 157--161.
\bibitem{HRSV} D. Hammer, A. Romashchenko, A. Shen and N. Vereshchagin,
  Inequalities for Shannon entropy and Kolmogorov complexity, \emph{J.
  Comput. System Sci.} 60 (2000), 442--464.
\bibitem{KM} Z. Kelley and R. Meka, Strong bounds for 3-progressions,
  \emph{2023 IEEE 64th Annual Symposium on Foundations of Computer
  Science (FOCS)}, 933--973; arXiv:2302.05537.
\bibitem{infinf} F. Mat\'u\v s,
  Infinitely Many Information Inequalities,
  \emph{2007 IEEE International Symposium on Information Theory},
  41--44.
\bibitem{MM15}
C.~Mejia, J.~A.~Montoya,
\emph{The almost-entropic regions are not semialgebraic},
 arXiv:1510.02658 [cs.IT], 2015
\url{https://arxiv.org/abs/1510.02658}
(withdrawn by the authors due to a flaw in the proof of the main result).
\bibitem{Ra} R. Raghavan, Improved bounds for 3-progressions,
  arXiv:2603.27045 (2026).
\bibitem{RS} I. Z. Ruzsa and E. Szemer\'edi, Triple systems with no six
  points carrying three triangles, in: \emph{Combinatorics (Proc. Fifth
  Hungarian Colloq., Keszthely, 1976)}, Vol. II, Colloq. Math. Soc.
  J\'anos Bolyai 18, North-Holland, Amsterdam, 1978, 939--945.
\bibitem{PR} Y. Takahashi, \emph{itp-entropy-region}, pull request
  34235 to the GitHub repository
  \texttt{lefttosolve2/open-math-agents}, 28 November 2026, prepared
  with OpenAI Codex (model GPT-6). The proof is the Lean file
  \texttt{proofs/itp-entropy-region.lean}.
  \url{https://github.com/lefttosolve2/open-math-agents/pull/34235};
  problem page: \url{https://lefttosolve.com/p/itp-entropy-region}.
\end{thebibliography}
\end{document}